\documentclass[11pt]{article}
\usepackage[authoryear]{natbib}
\bibpunct{(}{)}{;}{a}{}{,}
\IfFileExists{submission/layout.tex}{\def\submissiondir{submission/}}{\def\submissiondir{}}
\usepackage[letterpaper,margin=1.5in]{geometry}
\usepackage[T1]{fontenc}
\usepackage[utf8]{inputenc}
\usepackage{mathptmx}
\usepackage[protrusion=false]{microtype}
\usepackage{setspace}
\usepackage{amsmath,amssymb,amsthm,mathtools}
\usepackage{booktabs,tabularray}
\UseTblrLibrary{booktabs}
\usepackage{graphicx}
\graphicspath{{exhibits/}{../exhibits/}}
\usepackage{caption}
\usepackage{float}
\usepackage[hidelinks]{hyperref}
\usepackage{cleveref}

\newcommand{\papertitle}{Transparency Through Rumor}
\hypersetup{pdftitle={\papertitle},pdfauthor={}}
\ifdefined\pdfminorversion\pdfminorversion=7\fi
\renewcommand{\papertitle}{Transparency Through Rumor}
\newcommand{\workingauthors}{Senran Lin and Jubo Yan}
\hypersetup{pdfauthor={\workingauthors},pdftitle={\papertitle},
  pdfkeywords={rumors, verifiable disclosure, strategic communication, laboratory experiments}}
\newcommand{\appendixref}[2]{#1~\ref{#2}}
\theoremstyle{definition}
\newtheorem{hypothesis}{Hypothesis}
\newtheorem{proposition}{Proposition}
\newtheorem{condition}{Condition}

\begin{document}
  \thispagestyle{empty}
  \vspace*{1.5em}
  \begin{center}
    \begingroup
    \renewcommand{\thefootnote}{\fnsymbol{footnote}}
    {\LARGE\bfseries \papertitle\footnote{%
      We are grateful to Martin Dufwenberg for his substantial contributions to the development of this project.
      We thank Ben Greiner, Jeanne Hagenbach, Michael M{\"u}nch, Karl Schlag, and Jean-Robert Tyran for helpful comments and suggestions.
      We also thank Ying Yu and Lingyi Yang for conducting the experimental sessions.
      Ethics approval was granted by the Research Ethics Committee of the China Center for Behavioral Economics and Finance at Southwestern University of Finance and Economics (application no.~2025A01).
      Jubo Yan acknowledges financial support from the National Natural Science Foundation of China (Grant No.~72673210).}\par}
    \endgroup
    \setcounter{footnote}{0}
    \vspace{1.6em}
    \begin{minipage}[t]{.49\linewidth}
      \centering\setstretch{1.15}
      {\large Senran Lin\par}\medskip
      School of Economics\\
      University of Edinburgh\\[3pt]
      {\small\href{mailto:senranlin@outlook.com}{senranlin@outlook.com}}
    \end{minipage}\hfill
    \begin{minipage}[t]{.49\linewidth}
      \centering\setstretch{1.15}
      {\large Jubo Yan\par}\medskip
      Lingnan College\\
      Sun Yat-sen University\\[3pt]
    {\small\href{mailto:yanjubo@mail.sysu.edu.cn}{yanjubo@mail.sysu.edu.cn}}
    \end{minipage}\par
    \vspace{1.5em}
    \today
  \end{center}
  \renewenvironment{abstract}
    {\vspace{1.5em}\begin{center}\textbf{Abstract}\end{center}\setstretch{1.25}}
    {\par\vspace{1em}
     \noindent\textit{Keywords:} Rumors, strategic communication, verifiable disclosure, laboratory experiments.\par
     \smallskip\noindent\textit{JEL codes:} D82, D83, C72, C92.\par
     \clearpage}

\begin{abstract}
\noindent Rumors are pervasive in social life and often viewed as impeding information sharing. However, we show that even rumors that contain no information can elicit information that informed parties might otherwise withhold. Using a model of verifiable disclosure, we demonstrate how rumors can weaken incentives for information withholding, making it unsustainable and thereby fostering greater transparency. Our experiment supports the predicted separation incentives and finds worse receiver inference overall. Further analysis suggests this stems from a tension between informational gains and rumor-induced inference difficulties. Our analysis thus highlights that even entirely uninformative rumors can have instrumental value in information seeking.
\end{abstract}

\section{Introduction}
\label{sec:intro}

A longstanding concern in the study of rumors is that they may mislead receivers and disrupt information transmission \citep{donovan2007idle,garrett2011rumoring,difonzo2020communication}. However, when communication is strategic, rumors may affect not only how information is interpreted but also what information is disclosed in the first place. We explore the latter channel and establish a perhaps counterintuitive possibility: even rumors that draw on no information whatsoever can induce informed senders to disclose information more transparently. This finding points to a role for rumors in eliciting information without conveying any themselves.

In strategic communication, informed senders may benefit from withholding some of their information even when full disclosure is feasible. However, when receivers cannot distinguish rumors from messages sent by informed senders, the presence of rumors may undermine the incentives for partial disclosure. Messages that would otherwise induce favorable receiver actions may now lead to outcomes unfavorable to the sender. If revealing the state allows the sender to avoid such unfavorable responses, she may find it in her interest to do so. We demonstrate how this mechanism can operate in a game of verifiable disclosure, where the sender decides to what extent to disclose her information after privately observing the state. The baseline game admits both fully revealing and partial-disclosure equilibria, with the latter yielding a higher ex ante payoff for the sender. We show that there exists a class of state-independent rumor-generating processes that guarantees sender-side transparency in equilibrium: every equilibrium is sender separating, meaning that no two sender types use a common message with positive probability.

To better understand the implications of this theoretical finding, we address two empirical questions: First, does ruling out partial disclosure in equilibrium translate into more transparent sender behavior? Second, if rumors induce more transparent disclosure, do receivers also become better informed? Sender separation does not necessarily imply better receiver inference, as receivers cannot distinguish the sender's message from the rumor. To investigate these questions, we conduct a laboratory experiment that implements the disclosure game with and without rumors. Using the strategy method, we elicit the sender's contingent message plan, allowing us to identify her disclosure strategy directly rather than infer it from the realized message. To assess the accuracy and residual uncertainty of receiver inference, we elicit receivers' beliefs about the state. We also elicit senders' beliefs to examine how profitable partial disclosure can be.

In the experiment, senders disclose information more transparently in the presence of rumors: they are less likely to pool states and more likely to use distinct messages across states. Partial disclosure also appears less profitable, as evidenced by a decline in its best-case expected payoff implied by senders' beliefs. The receiver-side results, however, suggest a tension between the informational benefits of the strategic disclosure adjustment highlighted by our theory and the inference difficulties receivers experience in the presence of uninformative rumors. Receiver inference improves in the state where rumors discourage senders from withholding information but worsens in the state where rumors make it more difficult for receivers to interpret messages. When aggregating across states, we find that receivers' beliefs are less accurate and exhibit greater residual uncertainty.

Across disciplines, rumors are often viewed as potentially distorting beliefs and impairing receiver inference \citep{dubois2011rumors,minozzi2011jamming,difonzo2016validity,kim2019identifying}. Their informational consequences extend beyond belief formation: rumors can shape information acquisition and transmission, with downstream effects on prices and decisions \citep{banerjee1993economics,vanbommel2003rumors,ahern2015rumor,he2016information,bloch2018rumors}.
Our study highlights a complementary channel through which even uninformative rumors can have informational consequences: by altering informed individuals' incentives to disclose what they know. Rumors can thus play a role in eliciting information to which their producers have no access. This finding points to a potential instrumental value of rumors in information seeking, suggesting a possible economic motive for rumor generation.\footnote{We discuss this implication further in Section~\ref{sec:discussion}.} Our finding also speaks to the logic of unraveling in disclosure games, where sufficient conditions for full revelation often rely on at least one type in any nontrivial pool having a strict incentive to separate \citep{grossman1981warranties,milgrom1981goodnews,seidmannwinter1997verifiable,mathis2008fullrevelation}. We illustrate how even an uninformative rumor can generate such incentives in a game that otherwise admits partial-disclosure equilibria. In communication games, transmission noise can also sustain more informative equilibria by reducing effective preference conflict for some sender types \citep{blume2007noisy}, whereas in our disclosure game, rumors from a separate source can eliminate partial-disclosure equilibria by creating separation incentives. In a parallel study, \cite{yea2026persuasion} examine competitive persuasion under commitment, focusing on how fake news from a competing persuader affects an informed sender's choice of reporting strategy. In contrast, we examine whether rumors can elicit information that informed parties might otherwise strategically withhold.

\section{Disclosure Environment and Theory}
\label{sec:theory}

\subsection{Baseline Disclosure Game (BL)}\label{sec:BL_theory}

We consider a disclosure game $\Gamma^{\mathrm{BL}}$ with three states, Green ($G$), Yellow ($Y$), and Red ($R$), each occurring with probability $1/3$. The sender privately observes the realized state, denoted by her type $t\in T= \{G,Y,R\}$, and sends a \emph{verifiable} message $m\in M(t)$ to the receiver. This message must be consistent with the true state, but need not be fully revealing. We assume that all such messages are available:
$$M(t)=\{m\subseteq \{G,Y,R\}: t\in m\}.$$
After observing $m$, the receiver chooses an action $a\in A=\{w,x,y,z\}$, which determines the payoffs for both the sender and the receiver, as shown in Table~\ref{tab:BL}.

\begin{table}[H]\centering
\caption{Payoffs in the baseline disclosure game}\label{tab:BL}
\begin{tblr}{width=\linewidth,colspec={X[l] *{4}{X[c]}},colsep=3pt,rowsep=2pt}
\toprule
State & $w$ & $x$ & $y$ & $z$\\
\midrule
Green  & \(200,200\) & \(150,0\)   & \(0,0\)     & \(0,105\)\\
Yellow & \(300,100\) & \(200,200\) & \(0,0\)     & \(0,105\)\\
Red    & \(0,0\)     & \(0,0\)     & \(200,200\) & \(0,105\)\\
\bottomrule
\end{tblr}
\end{table}

In this game, the two parties' payoffs are aligned in states $G$ and $R$ but conflict in state $Y$: in state $Y$, the sender prefers the receiver choosing $w$, whereas the receiver prefers choosing $x$. This conflict gives the sender an incentive to pool states $G$ and $Y$. This structure, for example, captures environments in which an informed party is willing to distinguish severe situations but prefers to blur the distinction between mild and moderate ones.

\paragraph{Equilibrium in the baseline disclosure game}

Let $M:=\bigcup _{t\in T}M(t)$.
A sender strategy is $\sigma_s: T \to\Delta(M)$ with $\sigma_s(t) \in \Delta (M(t))$ for every $t\in T$. A receiver strategy is $\sigma_r : M\to \Delta(A) $, and the receiver's beliefs are represented by $\mu: M \to \Delta(T)$.

We adopt the perfect Bayesian equilibrium (henceforth, equilibrium), where (i) the sender's strategy maximizes her expected payoff given the receiver's strategy, (ii) the receiver's strategy maximizes his expected payoff given his beliefs, and (iii) the receiver's beliefs are updated according to Bayes' rule whenever possible.

An equilibrium is a \textbf{fully revealing equilibrium} (FRE) if the sender's message identifies the state with probability one. In $\Gamma^{\mathrm{BL}}$, an FRE can be sustained when the receiver holds skeptical beliefs following non-revealing messages, consistent with the classical unraveling logic \citep{grossman1981warranties,milgrom1981goodnews}. The existence of an FRE, however, does not imply that it is the unique equilibrium.\footnote{\citet{seidmannwinter1997verifiable} provide conditions for unique full revelation.} In fact, $\Gamma^{\mathrm{BL}}$ admits another class of equilibria in which the sender does not fully reveal the state.  We call an equilibrium a \textbf{partial disclosure equilibrium} (PDE) if two sender types use the same message with positive probability, so the receiver cannot always distinguish between the two states. For instance, suppose type $G$ and type $Y$ both send $m=\{G,Y\}$, while type $R$ sends a different message. Upon observing $m$, the receiver chooses $w$. Type $G$ then induces the same receiver action as under revealing $G$, while type $Y$ obtains $300$, rather than $200$ from sending $\{Y\}$. Thus, given the receiver's response to $m$, type $G$ has no incentive to separate, while type $Y$ strictly prefers sending $m$ to revealing her type with $\{Y\}$.

\begin{proposition}\label{prop:BL_eqa} The baseline disclosure game, $\Gamma^{\mathrm{BL}}$, admits exactly two classes of equilibria:
\begin{itemize}
    \item[(i)] fully revealing equilibria, and
    \item[(ii)] partial disclosure equilibria in which types $G$ and $Y$ send at least one common message with positive probability, while type $R$ never shares a message with either type.
\end{itemize}
\end{proposition}

\begin{proof}
For each sender type $t$, the singleton message $\{t\}$ is feasible only for that type.  Hence, verifiability implies $\mu(t\mid\{t\})=1$, including when the singleton message is off path. The receiver's unique best response to singleton messages are therefore
\begin{equation*}
    \sigma_r(w\mid\{G\})=
    \sigma_r(x\mid\{Y\})=
    \sigma_r(y\mid\{R\})=1.
\end{equation*}
Each sender can thus secure a payoff of $200$ by sending her singleton message. Since every message used with positive probability must be a best response, each type obtains at least $200$ in any equilibrium.

No action except $y$ gives type $R$ more than zero. Thus, every message in the support of type $R$'s strategy must induce action $y$ with probability one. Moreover, such a message cannot also be used by type $G$ or type $Y$, because action $y$ gives either type a payoff of $0$, whereas either can secure $200$ with their own singleton message. Hence, type $R$ never shares a message with another type. If an equilibrium is not fully revealing, some message must be used by more than one type; the preceding argument implies that the two types must be $G$ and $Y$. Hence, every equilibrium is either fully revealing or a partial-disclosure equilibrium of the form described in part (ii).

It remains to show that both classes are nonempty. For an FRE, let each type send its singleton message with probability one. The receiver then takes the actions specified above. For the four off-path messages, assign beliefs
\begin{equation*}
    \tilde{\mu}(Y\mid\{G,Y\})=
    \tilde{\mu}(Y\mid\{Y,R\})=
    \tilde{\mu}(Y\mid\{G,Y,R\})=
    \tilde{\mu}(G\mid\{G,R\})=1.
\end{equation*}
The receiver consequently chooses $x$ following the first three messages and $w$ following $\{G,R\}$. Type $G$ can obtain at most a payoff of $200$ by deviating, type $Y$ obtains $200$ from any deviation, and type $R$ obtains $0$ from any deviation. Thus, no type can profitably deviate, and this assessment is an FRE.

For a PDE, consider the sender strategy
\begin{equation*}
    \sigma_s^{\ast}(\{G,Y\}\mid G) =
    \sigma_s^{\ast}(\{G,Y\}\mid Y) =
    \sigma_s^{\ast}(\{R\}\mid R) =1.
\end{equation*}
After $\{G,Y\}$, Bayes' rule places equal positive probability on both $G$ and $Y$ and action $w$ is the unique best response. After $\{R\}$, the receiver chooses $y$. Types $G$, $Y$, and $R$ then obtain payoffs $200$, $300$, and $200$, respectively. Because each type obtains its maximal feasible payoff, no type can profitably deviate. For each off-path message, assign a belief that places positive probability only on types not excluded by that message, and let the receiver choose a best response. Together with the specified sender strategy and on-path behavior, these beliefs and actions form a PDE assessment.
\end{proof}

The PDE constructed above is sustained because both pooled types ($G$ and $Y$) attain their highest feasible payoffs, leaving neither with a strict incentive to separate. Such incentives underlie standard unraveling arguments for full revelation in every equilibrium, where they arise from conditions on players' preferences and the sender's ability to certify information \citep{grossman1981warranties,milgrom1981goodnews,seidmannwinter1997verifiable,mathis2008fullrevelation}. Holding preferences and the sender's feasible messages fixed, we next show how an uninformative rumor can instead generate a separation incentive by making pooling vulnerable to unfavorable receiver responses.

\subsection{Disclosure with simultaneously coexisting rumors (SIM)}\label{sec:SIM_theory}

Building upon the disclosure game $\Gamma^{\mathrm{BL}}$, we consider a communication environment in which an additional state-independent message coexists with the sender's message. This setting captures environments in which rumors circulate while the informed sender formulates her disclosure.

Specifically, consider a \emph{rumor-generating process} (RGP), a random device that produces an additional message according to a publicly known distribution \emph{independent} of the true state. The realized message therefore contains no information about the state, and we refer to it as a \textbf{rumor}. To focus on the strategically relevant case in which the rumor may be mistaken for the sender's message, we restrict the rumor to be drawn from the message space $M$. Let $q\in \Delta(M)$ denote the distribution governing the RGP. The sender does not observe the realized rumor before disclosing her message. The receiver then observes an unlabeled pair of messages, denoted by $m\mathbin{\&}m'$, and chooses an action without being able to distinguish the source of each message.

\paragraph{Equilibrium in the game with rumor}
Formally, let
\begin{equation*}
    \mathcal O=\{m\mathbin{\&}m':m,m'\in M\},
\end{equation*}
where $m\mathbin{\&}m'=m'\mathbin{\&}m$, denote the space of unlabeled message pairs. Given an RGP with distribution $q\in\Delta(M)$, we denote the resulting game by $\Gamma^{\mathrm{SIM}}(q)$. The sender's and receiver's payoffs remain identical to those in $\Gamma^{\mathrm{BL}}$, as specified in Table~\ref{tab:BL}. A sender strategy remains \(\sigma_s:T\to\Delta(M)\), whereas the receiver's strategy and beliefs are defined over observations:
\begin{equation*}
 \sigma_r:\mathcal O\to\Delta(A), \qquad \mu:\mathcal O\to\Delta(T).
\end{equation*}

We continue to analyze $\Gamma^{\mathrm{SIM}}(q)$ under perfect Bayesian equilibrium. An equilibrium of $\Gamma^{\mathrm{SIM}}(q)$ is a \textbf{sender separating equilibrium} (SSE) if the supports of the message distributions used by any two distinct sender types are pairwise disjoint. Unlike an FRE in $\Gamma^{\mathrm{BL}}$, an SSE describes only the sender's disclosure strategy and need not allow the receiver to perfectly identify the state, because the receiver observes an unordered and unlabeled sender-rumor message pair.

\begin{proposition}\label{prop:SIM_SSE}
There exists a class of rumor distributions such that, for every such $q$, every perfect Bayesian equilibrium of $\Gamma^{\mathrm{SIM}}(q)$ is a sender separating equilibrium.
\end{proposition}

This result contrasts with previous theoretical findings that external news of uncertain reliability can crowd out voluntary disclosure \citep{frenkel2026strategic,libgober2026grain}. We identify a setting in which even an entirely uninformative rumor can instead promote more transparent disclosure by eliminating partial-disclosure equilibria.

The proof in Appendix~\ref{sec:appendix} establishes this property for a class of RGPs. To illustrate how the rumor process makes partial disclosure unsustainable while supporting sender separation, consider one such distribution, $q^{\ast}$.
\begin{equation}\label{eq:qstar}
q^{\ast}(m)=
\begin{cases}
40/82, & m=\{G,Y\},\\
20/82, & m\in\{\{G,R\},\{G,Y,R\}\},\\
1/82, & m\in\{\{R\},\{Y,R\}\},\\
0, & \text{otherwise}.
\end{cases}
\end{equation}

Consider the canonical partial-disclosure strategy $\hat{\sigma}_s$ in which $\hat{\sigma}_s(\{G,Y\}|G)=\hat{\sigma}_s(\{G,Y\}|Y)=1$ and $\hat{\sigma}_s(\{R\}|R)=1$.
Under $\hat{\sigma}_s$, the receiver observes $\{G,Y\}\mathbin{\&}\{R\}$ with positive probability.
This observation can arise either when $\{G,Y\}$ is sent by type $G$ or $Y$ and $\{R\}$ is the rumor, or when $\{R\}$ is sent by type $R$ and $\{G,Y\}$ is the rumor.
By Bayes' rule, the receiver's belief $\mu$ is given by
\begin{equation*}
    \mu\left( G |\{G,Y\}\mathbin{\&} \{R\} \right)=  \mu\left( Y |\{G,Y\}\mathbin{\&} \{R\} \right)=\frac{\frac{1}{3} (\frac{1}{82})}{\frac{1}{3}(\frac{1}{82})+\frac{1}{3}(\frac{1}{82})+\frac{1}{3}(\frac{40}{82})}=1/42,
\end{equation*}
and
\begin{equation*}
    \mu\left( R |\{G,Y\}\mathbin{\&} \{R\} \right)=40/42.
\end{equation*}
The receiver therefore chooses $y$, giving type $G$ a payoff of $0$. By instead sending $\{G\}$, type $G$ uses a message that is never generated by the rumor process under $q^{\ast}$. Hence, whenever the receiver observes a pair containing $\{G\}$, it must be the type-$G$ sender's message, and the receiver infers the Green state. The receiver therefore chooses $w$, giving type $G$ a payoff of $200$. Thus, the canonical partial-disclosure strategy cannot be sustained.

The same rumor process nevertheless supports a sender separating equilibrium. Consider the pure strategy $\sigma_s^{\ast}$ defined by
\begin{equation*}
\sigma_s^{\ast}(\{t\}|t)=1
\quad
\text{for each }t\in\{G,Y,R\}.
\end{equation*}
Under $\sigma_s^{\ast}$ in $\Gamma^{\mathrm{SIM}}(q^{\ast})$, every on-path observation identifies the state: Because $\{G\}$ and $\{Y\}$ are never generated by the rumor process, observing either message identifies the state as $G$ or $Y$, respectively. If neither message appears, then the sender's message must be $\{R\}$, so the receiver infers state $R$. The receiver therefore chooses $w$, $x$, and $y$ in states $G$, $Y$, and $R$, respectively.

At any off-path observation $m\mathbin{\&}m'$, let the receiver assign probability one to state $Y$ if $Y\in m\cup m'$; otherwise, assign probability one to state $R$ if $R\in m\cup m'$; and assign probability one to state $G$ otherwise. The receiver correspondingly chooses $x$, $y$, or $w$.

Given the receiver's best responses to the specified beliefs, types $G$ and $R$ obtain their maximal feasible payoffs and therefore do not profitably deviate. Type $Y$ obtains $200$ by sending $\{Y\}$. For any alternative message in $M(Y)\setminus\{\{Y\}\}$, whenever it is paired with a rumor realization, the receiver assigns zero probability to state $G$ and therefore never chooses $w$. Since $w$ is the only action that gives type $Y$ more than $200$, type $Y$ has no profitable deviation. Therefore, the constructed assessment is an SSE.

This example illustrates the mechanism underlying Proposition~\ref{prop:SIM_SSE}: By diluting the informativeness of messages that may be used for partial pooling, it can induce receiver actions that are less desirable for some sender types and thereby make partial disclosure unattractive. At the same time, the RGP has no or limited impact on the sender's fully revealing strategy, thereby making sender separation sustainable. This improves sender-side transparency.

\paragraph{Proof Sketch}
To establish completeness, we construct a class of RGPs under which $\{G\}$ guarantees type $G$ its highest feasible payoff, while any non-singleton message used by type $G$ would induce an unfavorable receiver response with positive probability; hence, type $G$ must send $\{G\}$. Once type $G$ separates, any message used by type $Y$ must induce $x$ for every rumor realization.  Such a message cannot also be used by type $R$, who would then obtain zero and could profitably deviate to $\{R\}$. Thus, no two sender types use a common message in equilibrium. Equilibrium existence follows from standard results.

Outside the class of RGPs identified in the proof, partial disclosure can remain sustainable. For instance, the canonical PD strategy can be supported in equilibrium under $\tilde{q}$ with $\tilde{q}(\{G\})=\tilde{q}(\{R\})=1/2$.

Propositions \ref{prop:BL_eqa} and \ref{prop:SIM_SSE} yield a sharp contrast in sender disclosure strategies. While the baseline game admits both fully revealing and partial-disclosure equilibria, the simultaneous-rumor game admits only sender separating equilibria for the class of rumor distributions identified above. This comparison motivates our hypotheses on sender disclosure behavior. We also investigate the sender's incentives underlying these disclosure strategies. Because sender separation does not necessarily imply that the receiver perfectly identifies the state in the presence of an unlabeled rumor, we examine receivers' beliefs about the state.

\section{Experimental Design}
\label{sec:design}

The experiment uses a between-subject design with a baseline treatment (BL) and a simultaneous-rumor treatment (SIM), corresponding to the two games analyzed in Section \ref{sec:theory}.\footnote{The experimental design and hypotheses were preregistered before data collection (AsPredicted, May 31, 2026).} BL implements the baseline disclosure game $\Gamma^{\mathrm{BL}}$, while SIM implements $\Gamma^{\mathrm{SIM}}(q^{\ast})$.

In BL, we elicit the sender's decisions using the strategy method. Before the state is realized, the sender specifies the message she would send in each of the three states; once the state is realized, the corresponding message is sent, allowing no further change. For each state, the available messages are restricted to verifiable messages containing that state; for example, $\{R\}$ is unavailable in states $G$ and $Y$. The use of the strategy method is particularly important in disclosure-game experiments because a realized message generally does not identify the sender's contingent disclosure strategy: the same observed message can be consistent with different messaging strategies across states.\footnote{\raggedright For example, observing $\{G,Y\}$ in state $G$ is consistent with the partial-disclosure strategy $(\{G,Y\},\{G,Y\},\{R\})$, but also with the fully revealing strategy $(\{G,Y\},\{Y\},\{R\})$.} This sender-side strategy method therefore allows us to classify disclosure strategies directly. The receiver takes action after observing the sent message. The payoffs are specified in Table~\ref{tab:BL}.

The SIM treatment follows a procedure similar to that for BL, with the addition of a rumor message. In this treatment, we use the distribution $q^{\ast}$ introduced in Section \ref{sec:SIM_theory}, which assigns probabilities $40/82$, $20/82$, $20/82$, $1/82$, and $1/82$ to $\{G,Y\}$, $\{G,R\}$, $\{G,Y,R\}$, $\{R\}$, and $\{Y,R\}$, respectively. The sender specifies her message for each state \emph{without} observing the realized rumor. The receiver then observes the sender's message and the rumor as an unlabeled pair and takes an action.

We conducted 10 experimental sessions with a total of 178 subjects for BL and SIM treatments.
Subjects first completed $20$ unpaid practice rounds against computerized partners and then $10$ paid rounds with human partners, with fixed roles and random rematching. We paired the five BL sessions with the five SIM sessions by the sequences of state draws assigned to senders. Each of the 44 SIM senders had a BL counterpart with the same ten-round sequence. One BL sender was unmatched.\footnote{The experiment was programmed in oTree \citep{chen2016otree}. See Appendix~\ref{app:procedures} for the experimental procedures.} Earnings were based on one randomly selected paid round. In the final paid round, we unexpectedly elicited beliefs with incentives from both senders and receivers.\footnote{Beliefs were elicited using a binarized scoring rule (BSR). Appendix~\ref{app:measurement} details how we elicited beliefs and constructed the measures.}

\paragraph{Sender disclosure and expected payoffs}
We classify sender behavior according to the disclosure strategies highlighted by the theory. We refer to \textbf{PD} as shorthand for a $G$-$Y$ partial-disclosure strategy, in which the sender specifies the same message in state $G$ and $Y$ and a different message in state $R$. We also use \textbf{FR} to denote a fully revealing strategy, in which the three state-contingent messages are distinct.

Proposition~\ref{prop:BL_eqa} shows that BL admits both fully revealing and partial-disclosure equilibria, whereas Proposition~\ref{prop:SIM_SSE} implies that every PBE of SIM under $q^{\ast}$ is a sender separating equilibrium. This contrast motivates our main hypotheses on sender disclosure behavior:

\begin{hypothesis}\label{H1:sender_behavior}
Relative to BL:
\begin{enumerate}
\item[(a)] senders use PD less often in SIM;
\item[(b)] senders use FR more often in SIM.
\end{enumerate}
\end{hypothesis}

A key step underlying Proposition~\ref{prop:SIM_SSE} is that, when the receiver updates according to Bayes' rule and best responds, type $G$'s unique optimal choice is to send $\{G\}$ in $\Gamma^{\mathrm{SIM}}(q^{\ast})$. Thus, PD cannot be supported in any equilibrium of $\Gamma^{\mathrm{SIM}}(q^{\ast})$, whereas it can be sustained in $\Gamma^{\mathrm{BL}}$.
If senders move away from PD in SIM, as Hypothesis~\ref{H1:sender_behavior} predicts, we next ask whether this shift is accompanied by a decline in how profitable PD can be.

\begin{hypothesis}\label{H2:sender_incentive}
The sender's expected payoff from PD is lower in SIM than in BL.
\end{hypothesis}

\paragraph{Receiver inference}

Proposition~\ref{prop:SIM_SSE} establishes sender separation but does \textit{not} imply that the receiver perfectly identifies the state. In SIM, the receiver observes an unlabeled sender message--rumor pair and may therefore remain uncertain about the state. We examine whether greater sender transparency translates into more informative receiver inference.

We examine receiver inference along two complementary dimensions: belief accuracy and residual uncertainty. Belief accuracy captures how closely receivers' beliefs align with the underlying state, whereas residual uncertainty captures how dispersed their beliefs remain across possible states. First, we measure belief accuracy using the Brier score. Let $O$ denote the receiver's random observation,
\begin{equation*}
BS
=
\frac{1}{3}\sum_{t^\ast\in\{G,Y,R\}}
\mathbb{E}_{O\mid t^\ast}
\left[
\sum_{t\in\{G,Y,R\}}
\left(
\hat{\mu}(t\mid O)-\mathbf{1}\{t=t^\ast\}
\right)^2
\right].
\end{equation*}
where the expectation averages over all observations that may arise in state $t^\ast$, weighted by their probabilities. Lower values indicate more accurate beliefs.

Second, we measure receivers' residual uncertainty about the state using belief entropy.
\begin{equation*}
H=\mathbb{E}_O
\left[
-\sum_{t\in\{G,Y,R\}}
\hat{\mu}(t\mid O)\log\hat{\mu}(t\mid O)
\right].
\end{equation*}
where the expectation is taken over the treatment-induced distribution of observations, with $0\log 0:= 0$. Lower values indicate less residual uncertainty.

\begin{hypothesis}\label{H3:receiver_inference} Relative to BL: \begin{enumerate}
    \item[(a)] receivers have lower Brier scores in SIM;
    \item[(b)] receivers have lower belief entropy in SIM. \end{enumerate}
\end{hypothesis}

\section{Sender Disclosure}\label{sec:sender-results}
Under the environment with rumor, senders behave more transparently.
Relative to BL, PD strategies are less frequently used in SIM, whereas FR strategies are more frequent. The share of PD strategies falls from $0.411$ in BL to $0.248$ in SIM ($p=0.042$, subject-level one-sided rank-sum test), while the share of FR strategies rises from $0.589$ to $0.725$ ($p=0.069$). Accounting for round and sequence fixed effects in linear probability models yields similar treatment-effect estimates: SIM reduces PD by $16.82$ percentage points ($p=0.005$) and increases FR by $14.09$ percentage points ($p=0.028$) (\appendixref{Table}{tab:figure1-regressions}). Thus, both parts of Hypothesis~\ref{H1:sender_behavior} are supported.

\begin{figure}[!htbp]\centering
  \includegraphics[width=\textwidth]{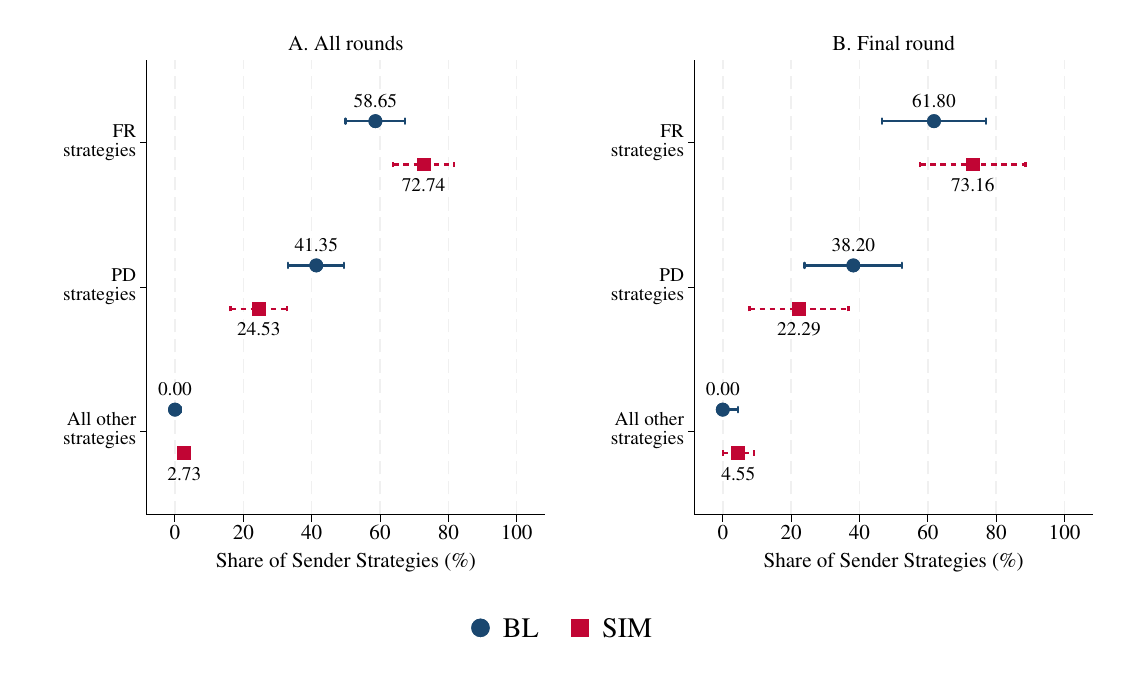}
  \caption{\textbf{Sender-strategy categories by treatment.} Adjusted shares from separate linear probability models for FR (distinct messages), PD (pooling Green and Yellow only), and Other. Both panels include 45 BL and 44 SIM senders and matched-sequence fixed effects. Panel A uses all sender-rounds with round fixed effects; Panel B uses the final round. Intervals are 95\% confidence intervals with standard errors clustered by sender.}
  \label{fig:section4-behavior-all-fr-pd}
\end{figure}

Moreover, sender strategies are overwhelmingly concentrated in FR and PD in both treatments, so the decline in PD is largely mirrored by the increase in FR. Panel A of \Cref{fig:section4-behavior-all-fr-pd} plots the predicted probabilities from these linear probability models.\footnote{\appendixref{Figure}{fig:canonical-strategies} reports the corresponding comparison for the canonical FR plan $(\{G\},\{Y\},\{R\})$ and PD plan $(\{G,Y\},\{G,Y\},\{R\})$.}

The same qualitative pattern is observed in the final round (Panel B of \Cref{fig:section4-behavior-all-fr-pd}), although neither difference is statistically significant ($p=0.126$ for PD; $p=0.302$ for FR). The final round is also the round in which beliefs were elicited, providing the basis for our subsequent examination of the sender's imputed expected payoff from PD.

\begin{figure}[H]\centering
  \includegraphics[width=\textwidth]{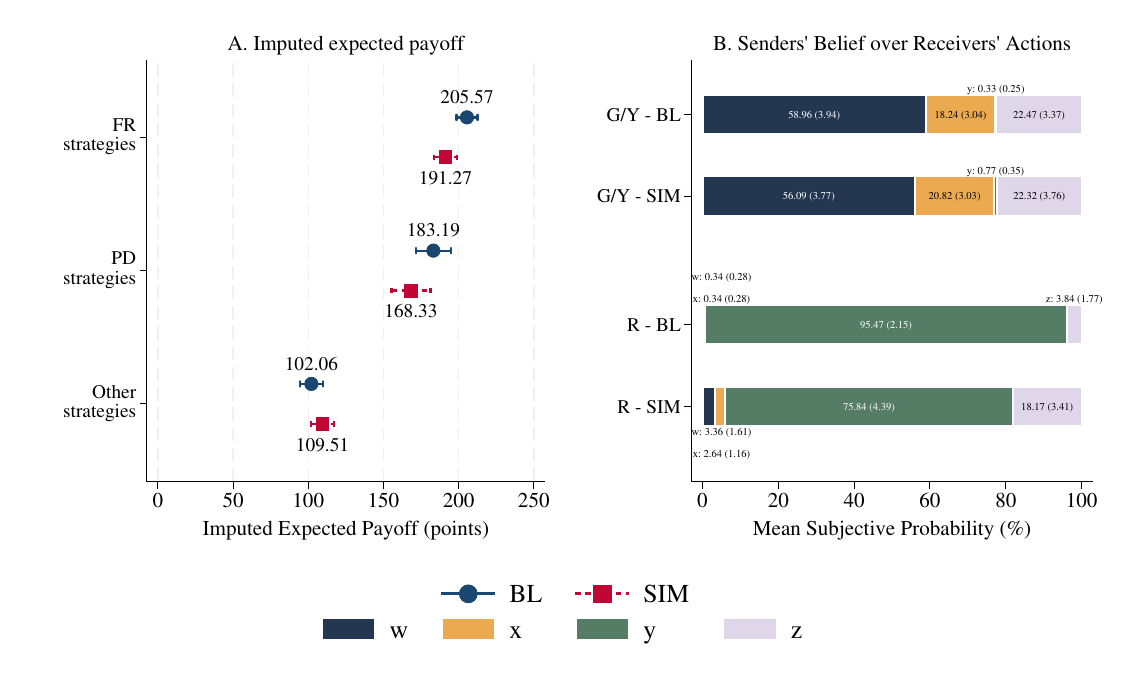}
  \caption{\textbf{Belief-imputed expected payoffs and sender beliefs.} Panel A averages each sender's highest expected payoff within class (42 FR, 7 PD, 15 Other). Payoffs weight states equally and integrate over rumors in SIM. Means are unadjusted, with 95\% confidence intervals across senders. Panel B shows mean subjective probabilities of receiver actions for the pooled Green/Yellow message and the Red message in each sender's best PD strategy. Ties receive equal weight. Bars sum to 100\%; parentheses report sender-level standard errors. Final-round beliefs: 45 BL and 44 SIM senders.}
  \label{fig:section4-sender-belief-payoff}
\end{figure}

Having found support for the predicted decline in PD use under SIM, we also find that PD's maximum belief-imputed expected payoff is lower in SIM than in BL. Because PD encompasses multiple strategies, we calculate the expected payoff of each PD strategy using the sender's elicited beliefs about receiver actions following the messages specified by that strategy. For each sender, the highest of these expected payoffs, attained by the sender's \emph{best PD strategy}, serves as our benchmark for PD's potential profitability.\footnote{We elicit senders' beliefs about receiver actions following each message rather than receivers' strategies to keep the elicitation task manageable. Accordingly, our measure captures the maximum expected payoff implied by reported beliefs, rather than necessarily the payoff assessment underlying senders' choices.} Panel A of \Cref{fig:section4-sender-belief-payoff} shows that this benchmark is lower in SIM ($168.33$ points) than in BL ($183.19$ points, one-sided $t$-test, $p=0.045$). Thus, Hypothesis~\ref{H2:sender_incentive} is supported.

We next zoom in on senders' beliefs about receiver actions under their best PD strategies. Panel B of \Cref{fig:section4-sender-belief-payoff} reports these beliefs.\footnote{\appendixref{Figure}{fig:sender-beliefs-all-pd-strategies} reports the payoff-maximizing probabilities for all seven PD strategies.} For the message shared across states Green and Yellow in each sender's best PD strategy, the mean subjective probability of inducing the payoff-maximizing action $w$ does not differ significantly between SIM and BL (two-sided two-sample $t$-test, $p=0.601$). In contrast, for the state-Red message in the same PD strategy, the mean subjective probability of inducing the payoff-maximizing action $y$ is significantly lower under SIM (two-sided two-sample $t$-test, $p<0.001$), while the mean subjective probability of inducing the safe action $z$ is significantly higher (two-sided two-sample $t$-test, $p<0.001$). Consistent with this pattern, the mean imputed payoff is $179.32$ in BL and $176.66$ in SIM for Green/Yellow, compared with $190.93$ and $151.68$ for Red. Weighting by state probabilities, Green/Yellow accounts for only $1.77$ of the $14.86$ decline in Panel A, compared with $13.08$ for Red. Taken together, the lower imputed payoff from the best PD strategy under SIM is concentrated in state Red, where senders expect it to induce the receiver's safe action more often at the expense of the action that maximizes the sender's payoff.\footnote{\appendixref{Table}{tab:sender-session-pairs} reports SIM--BL differences in sender behavior and mean imputed payoffs from senders' best PD strategies by matched session pair.}

\section{Receiver Inference}
\label{sec:receiver-results}

Our theoretical analysis and experimental evidence show that uninformative rumors can discipline strategic disclosure. However, whether this increased sender transparency translates into more effective information transmission remains an empirical question. We examine receiver inference through two complementary dimensions: belief accuracy and residual uncertainty.

The Brier score and belief entropy show that this strategic transparency does not translate into more informative receiver inference (Table~\ref{tab:receiver-inference-by-state}). The Brier score increases from $0.215$ in BL to $0.301$ in SIM, indicating lower accuracy in identifying the underlying state. Belief entropy increases from $0.213$ in BL to $0.359$ in SIM, indicating greater residual uncertainty about the state.\footnote{For each receiver, we evaluate final-round elicited beliefs over the treatment-specific distribution of observations. In BL, this distribution is generated by the messages specified for each state in senders' final-round strategies, with each state weighted by its $1/3$ prior probability. In SIM, the two measures are additionally averaged over the rumor distribution $q^{\ast}$. We then average equally across the $45$ BL and $44$ SIM receivers. The same qualitative pattern emerges when the distribution of sender messages is constructed using sender strategies from all ten rounds; see \appendixref{Table}{tab:receiver-inference-all-rounds}.} Therefore, neither part of Hypothesis~\ref{H3:receiver_inference} is supported.

\begin{table}[H]\centering
\caption{Receiver inference by state: final-round sender strategies}
\label{tab:receiver-inference-by-state}
\begingroup\small
\begin{tblr}{
    width=\linewidth,
    colspec={X[1.20,l] *{2}{X[0.78,c]} X[0.92,c] X[1.23,c] X[1.42,c]},
    rowsep=2pt,
    colsep=3pt
}
\toprule
& {BL\\mean} & {SIM\\mean} & {SIM--BL}
& {Receiver-only\\\(p\)-value}
& {Joint-bootstrap\\\(p\)-value} \\
\midrule

\textbf{Brier score}
& 0.215 & 0.301 & +0.086 & $<0.001$ & 0.065 \\
\quad $BS(G)$
& 0.359 & 0.282 & -0.077 & 0.072 & 0.407 \\
\quad $BS(Y)$
& 0.268 & 0.286 & +0.017 & 0.728 & 0.782 \\
\quad $BS(R)$
& 0.019 & 0.337 & +0.319 & $<0.001$ & $<0.001$ \\

\midrule

\textbf{Entropy}
& 0.213 & 0.359 & +0.146 & $<0.001$ & 0.003 \\
\quad $H(G)$
& 0.233 & 0.229 & -0.004 & 0.908 & 0.955 \\
\quad $H(Y)$
& 0.369 & 0.395 & +0.026 & 0.529 & 0.709 \\
\quad $H(R)$
& 0.036 & 0.453 & +0.418 & $<0.001$ & $<0.001$ \\

\midrule
Senders & 45 & 44 & & & \\
Receivers & 45 & 44 & & & \\
\bottomrule
\end{tblr}
\endgroup\par\smallskip
\begin{minipage}{\linewidth}
\setstretch{1.0}\footnotesize
\noindent \textit{Notes:} For each state, we weight final-round receiver beliefs by final-round sender-message frequencies, using every sender's contingent message for that state. SIM also integrates over rumors using unordered pairs. Overall scores weight states and receivers equally. Lower Brier scores indicate greater accuracy; lower entropy indicates less uncertainty. Two-sided receiver-only $t$ tests hold sender frequencies fixed. The joint bootstrap resamples matched sender-sequence blocks across treatments within seed and independently resamples receivers within treatment and session. The unmatched BL sequence remains BL-only. Scores are recomputed in 19,999 draws. Bootstrap $p$-values use absolute centered differences and a plus-one correction. No multiplicity adjustment is applied.
\end{minipage}

\end{table}

Two possibilities may account for the lack of improvement in receiver inference. First, even if observed behavior converges to equilibrium, sender disclosure in BL may already be sufficiently transparent because BL admits fully revealing equilibria. In this case, there would be little scope for further improvement in SIM. The sender-disclosure results in Section \ref{sec:sender-results}, however, do not support this explanation: they show a clear shift away from PD and toward FR strategies in SIM relative to BL. Second, observed behavior in SIM may not yet have converged to equilibrium. We next examine receiver inference across states, guided by the separation logic underlying Proposition~\ref{prop:SIM_SSE}.

This logic begins with type $G$ sending only $\{G\}$ in SIM. Consistent with this logic, in the final round, $31$ of $44$ SIM senders ($70.45\%$) specified $\{G\}$ for the Green state, compared with $27$ of $45$ BL senders ($60.00\%$). This sender-side shift is accompanied by improved receiver inference in that state. The state-specific Brier score $BS(G)$ falls from $0.359$ in BL to $0.282$ ($p=0.072$) while residual uncertainty changes little: $H(G)$ decreases from $0.233$ to $0.229$ ($p=0.908$).\footnote{\raggedright For each state $t\in\{G,Y,R\}$, the state-specific Brier score and entropy are
$BS(t)=\mathbb{E}_{O\mid t}\left[
\sum_{j\in\{G,Y,R\}}
\left(\hat{\mu}(j\mid O)-\mathbf{1}\{j=t\}\right)^2
\right]$, $H(t)=\mathbb{E}_{O\mid t}[
-\sum_{j\in\{G,Y,R\}}
\hat{\mu}(j\mid O)\log\hat{\mu}(j\mid O)]$,
where the expectation is taken over the treatment-specific distribution of observations conditional on state $t$. Reported values are unadjusted treatment means across receivers.}
In the final round, conditional on the Green state, the average posterior probability assigned to $G$, $\mathbb{E}[\hat{\mu}(G|O) \mid G]$, increases from $0.741$ in BL to $0.784$ in SIM ($p=0.046$).\footnote{
This quantity is $\sum_{m\in M}P(m\mid G)\hat{\mu}(G\mid m)$ in BL, where $P(m\mid G)$ is the distribution of messages specified for the Green state in senders' final-round strategies. In SIM, this quantity is $\sum_{m\in M}\sum_{m'\in \operatorname{supp} q^{\ast}}
P(m\mid G)q^{\ast}(m')\hat{\mu}(G\mid\{m,m'\})$, where $q^{\ast}(m')$ is the rumor distribution. We compute the weighted probability separately for each receiver and then average across receivers within treatment. Reported $p$-values are from two-sided unequal-variance $t$-tests at the receiver level.} This pattern thus supports the rumor-induced separation incentive identified in the theory and suggests informational benefits from discouraging strategic withholding.

The next step in the equilibrium argument concerns type $Y$. If receivers believe that type $G$ sends only $\{G\}$, then a non-singleton message such as $\{G,Y\}$ cannot effectively mimic Green; in equilibrium, any message used by type $Y$ must not induce $w$.
The data, however, only partially reflect this separation logic. In the final round, $10$ of $44$ senders use the same message in the Green and Yellow states and a different message in the Red state, i.e., they adopted a PD strategy. Receiver inference in the Yellow state also shows little improvement. Conditional on the Yellow state, receivers assign an average posterior probability of $0.225$ to Green in SIM, which is not significantly different from $0.259$ in BL ($p=0.252$). The average posterior probability that receivers assign to the true state, $\mathbb{E}[\hat{\mu}(Y|O) \mid Y]$, is also nearly unchanged, from $0.738$ in BL to $0.727$ in SIM ($p=0.717$).
Moreover, receivers assign significantly more posterior probability to Red: $\mathbb{E}[\hat{\mu}(R|O) \mid Y]$ increases from $0.002$ in BL to $0.048$ in SIM ($p<0.001$). Consistent with these posterior patterns, neither $BS(Y)$ nor $H(Y)$ differs significantly between BL and SIM: $BS(Y)$ is $0.268$ in BL and $0.286$ in SIM ($p=0.728$), while $H(Y)$ is $0.369$ and $0.395$, respectively ($p=0.529$).

Type $R$ faces a different identification problem: while $\{R\}$ identifies Red in BL, the rumor process in SIM can generate the same message, so its presence in an unlabeled pair does not by itself identify the sender's type. Empirically, receiver inference becomes worse in the Red state, with posterior probability shifting away from the true state toward both Green and Yellow. Conditional on the Red state, $\mathbb{E}[\hat{\mu}(R|O) \mid R]$ decreases from $0.980$ to $0.694$ ($p<0.001$). The lower posterior probability assigned to Red is accompanied by higher posterior probabilities assigned to both Green and Yellow: $\mathbb{E}[\hat{\mu}(G\mid O)\mid R]$ increases from $0.009$ to $0.145$ ($p<0.001$), while $\mathbb{E}[\hat{\mu}(Y\mid O)\mid R]$ increases from $0.010$ to $0.161$ ($p<0.001$). Both $BS(R)$ and $H(R)$ increase significantly, from $0.019$ to $0.337$ ($p<0.001$) and from $0.036$ to $0.453$ ($p<0.001$), respectively. Together, these findings illustrate the inference difficulties receivers experience in the presence of rumors.

Overall, the rumor environment does not improve receiver inference relative to BL. The improvement in the Green state is consistent with the rumor-induced separation incentive identified in the theory, whereby type $G$ strictly prefers to separate. This improvement, however, does not extend to the remaining states: receiver inference changes little in Yellow and becomes less accurate in Red, offsetting the improvement in Green.\footnote{Red contributes $0.106$ to the net increase of $0.086$ in the Brier score and accounts for approximately $95.06\%$ of the overall increase in belief entropy.} This contrast highlights the tension between the informational benefits of reshaping disclosure incentives and the inference difficulties arising when informed messages coexist with rumors.

\section{Discussion}
\label{sec:discussion}

We show that rumors, even when they contain no information whatsoever about the underlying state, can elicit information that informed parties might otherwise withhold. We establish this possibility by constructing a disclosure game in which rumor-generating processes can make partial disclosure vulnerable to unfavorable receiver responses while preserving the incentives for sender separation. For a class of such processes, every perfect Bayesian equilibrium is sender separating. Our experiment shows that senders respond to rumors by disclosing information more transparently and further suggests that, in practice, improvements in receiver belief accuracy associated with discouraging strategic withholding may be outweighed by the difficulties rumors create in interpreting messages.

Our theoretical analysis points to a potential instrumental value of rumors even when they contain no information at all.
Takeover negotiations offer suggestive evidence that rumors can elicit information. In response to media speculation, \citet{spectris2025possible} disclosed a proposed offer value of \pounds{}37.63 per share, and \citet{alperovych2021rumors} find greater deal-value observability for rumored acquisitions of unlisted firms.
Whereas previous studies examine voluntary disclosure in the presence of potentially informative news from other sources \citep{libgober2026grain,frenkel2026strategic}, our analysis suggests that uninformed parties need not possess information themselves to induce its disclosure. Information seekers may thus find it useful to generate rumors at random, not out of a desire to bias others' beliefs, but to elicit information from those who possess it. A possible economic motive for rumor generation is therefore the demand for information itself. When rumors arise from an unmet demand for information, suppressing them may undermine transparency by restoring incentives for strategic withholding.

By isolating the information-eliciting role of rumors from their informative role, our theoretical analysis provides a benchmark for studying the distinct economic functions of messages in communication. This distinction draws attention to factors that may shape the capacity of messages to elicit information even at a given level of informativeness. These include procedural features of communication, such as the timing of message observation and the scope for strategic responses.

\pdfbookmark[1]{References}{references}
\begingroup
  \setstretch{1.00}
  \setlength{\bibsep}{4pt}
  \bibliography{\submissiondir references}
\endgroup

\singlespacing
\clearpage
\appendix
\section{Proof of Proposition~\ref{prop:SIM_SSE}}\label{sec:appendix}

\begin{proof}
First, we construct a class of RGPs satisfying
\begin{equation*}
q(\{G\})=q(\{Y\})=0,
\end{equation*}
so that singleton messages $\{G\}$ and $\{Y\}$ can perfectly identify the corresponding sender types.
Let
\begin{equation*}
M_q=\{\{G,Y\},\{G,Y,R\},\{R\},\{Y,R\},\{G,R\}\}
\end{equation*}
denote the support of the RGP. To reduce the degrees of freedom and simplify the resulting conditions, consider RGPs satisfying
\begin{equation*}
\begin{aligned}
q(\{G,Y\})&=2\alpha, & q(\{G,Y,R\})&=\alpha, & q(\{R\})&=\beta,\\
q(\{Y,R\})&=\beta, & q(\{G,R\})&=\alpha.
\end{aligned}
\end{equation*}
where $\alpha,\beta>0$ and $4\alpha+2\beta=1$.

Because $q(\{G\})=0$, sending $\{G\}$ identifies state $G$ and guarantees type $G$ its highest feasible payoff. Hence, any non-singleton message $m\in M(G)$ used by type $G$ must induce $w$ for every observation $m\mathbin{\&}m'$ with $m'\in M_q$.
For $w$ to be a best response at $m\mathbin{\&}m'$, it must weakly outperform the safe action $z$. Using Bayes' rule, this condition is equivalent to the following necessary condition:
\begin{align}
&19\sigma_s(m\mid G)-\sigma_s(m\mid Y)-21\sigma_s(m\mid R) \nonumber\\
&\qquad\geq
\left[
-19\sigma_s(m'\mid G)
+\sigma_s(m'\mid Y)
+21\sigma_s(m'\mid R)
\right]\frac{q(m)}{q(m')}.
\label{eq:w-inducement}
\end{align}

We show that, for the RGPs specified above, the following sufficient condition rules out all non-singleton messages for type $G$.
\begin{condition}\label{con:beta-alpha}
    $\frac{\beta}{\alpha}<\frac{1}{19}$.
\end{condition}
The distribution $q^{\ast}$ used in the main text satisfies Condition \ref{con:beta-alpha}.

For $m=\{G,Y\}$, since $
\frac{q(\{G,Y\})}{q(\{G,Y,R\})} =\frac{q(\{G,Y\})}{q(\{G,R\})}
=2$, applying \eqref{eq:w-inducement} to
$\{G,Y\}\mathbin{\&}\{G,Y,R\}$ and
$\{G,Y\}\mathbin{\&}\{G,R\}$ gives
\begin{equation*}
19\sigma_s(\{G,Y\}\mid G)
+38\sigma_s(\{G,Y,R\}\mid G)
\geq
42\sigma_s(\{G,Y,R\}\mid R),
\label{eq:GY-high-1}
\end{equation*}
and
\begin{equation*}
19\sigma_s(\{G,Y\}\mid G)
+38\sigma_s(\{G,R\}\mid G)
\geq
42\sigma_s(\{G,R\}\mid R).
\label{eq:GY-high-2}
\end{equation*}
Combining these two inequalities yields
\begin{align*}
&42\bigl[
\sigma_s(\{G,Y,R\}\mid R)
+\sigma_s(\{G,R\}\mid R)
\bigr]\\
&\qquad\leq
38\bigl[
\sigma_s(\{G,Y\}\mid G)
+\sigma_s(\{G,Y,R\}\mid G)
+\sigma_s(\{G,R\}\mid G)
\bigr]\leq 38.
\end{align*}
Since type $R$'s other feasible messages are $\{R\}$ and $\{Y,R\}$, this implies
\begin{equation}
\sigma_s(\{R\}\mid R)
+\sigma_s(\{Y,R\}\mid R)
\geq\frac{2}{21}.
\label{eq:GY_ineq_1}
\end{equation}

Applying \eqref{eq:w-inducement} to
$\{G,Y\}\mathbin{\&}\{R\}$ and
$\{G,Y\}\mathbin{\&}\{Y,R\}$ gives
\begin{align*}
19\sigma_s(\{G,Y\}\mid G)
&\geq
42\frac{\alpha}{\beta}\sigma_s(\{R\}\mid R),\\
19\sigma_s(\{G,Y\}\mid G)
&\geq
42\frac{\alpha}{\beta}\sigma_s(\{Y,R\}\mid R).
\end{align*}
Adding the two inequalities yields
\begin{equation}
\begin{aligned}
\sigma_s(\{R\}\mid R)
+\sigma_s(\{Y,R\}\mid R)
&\leq
\frac{19}{21}\frac{\beta}{\alpha}
\sigma_s(\{G,Y\}\mid G)\\
&\leq
\frac{19}{21}\frac{\beta}{\alpha}.
\end{aligned}
\label{eq:GY_ineq_2}
\end{equation}
Under Condition \ref{con:beta-alpha}, the upper bound in \eqref{eq:GY_ineq_2} is below $2/21$, contradicting \eqref{eq:GY_ineq_1}. Thus, type $G$ cannot use $\{G,Y\}$.

For $m=\{G,Y,R\}$, applying \eqref{eq:w-inducement} to
$\{G,Y,R\}\mathbin{\&}\{R\}$ and
$\{G,Y,R\}\mathbin{\&}\{Y,R\}$ gives
\begin{align*}
19\sigma_s(\{G,Y,R\}\mid G)
&\geq
21\frac{\alpha}{\beta}\sigma_s(\{R\}\mid R),\\
19\sigma_s(\{G,Y,R\}\mid G)
&\geq
21\frac{\alpha}{\beta}\sigma_s(\{Y,R\}\mid R).
\end{align*}

Combining the two inequalities yields
\begin{equation}
\begin{aligned}
\sigma_s(\{R\}\mid R)+\sigma_s(\{Y,R\}\mid R)
&\leq
\frac{38}{21}\frac{\beta}{\alpha}
\sigma_s(\{G,Y,R\}\mid G)\\
&\leq
\frac{38}{21}\frac{\beta}{\alpha}.
\end{aligned}
\label{eq:GYR_ineq_1}
\end{equation}

Applying \eqref{eq:w-inducement} to
$\{G,Y,R\}\mathbin{\&}\{G,R\}$ gives
\begin{equation*}
19
\geq
21\sigma_s(\{G,Y,R\}\mid R)
+21\sigma_s(\{G,R\}\mid R).
\end{equation*}
Since type $R$'s other feasible messages are $\{R\}$ and $\{Y,R\}$, this implies
\begin{equation}
\sigma_s(\{R\}\mid R)
+\sigma_s(\{Y,R\}\mid R)
\geq
\frac{2}{21}.
\label{eq:GYR_ineq_2}
\end{equation}

Under Condition \ref{con:beta-alpha}, the upper bound in \eqref{eq:GYR_ineq_1} is below $2/21$, contradicting \eqref{eq:GYR_ineq_2}. Thus, type $G$ cannot use $\{G,Y,R\}$.

For $m=\{G,R\}$, applying \eqref{eq:w-inducement} to
$\{G,R\}\mathbin{\&}\{R\}$ and
$\{G,R\}\mathbin{\&}\{Y,R\}$ gives
\begin{align*}
19\sigma_s(\{G,R\}\mid G)
&\geq
21\frac{\alpha}{\beta}\sigma_s(\{R\}\mid R),\\
19\sigma_s(\{G,R\}\mid G)
&\geq
21\frac{\alpha}{\beta}\sigma_s(\{Y,R\}\mid R).
\end{align*}
Adding these inequalities yields
\begin{equation}
\sigma_s(\{R\}\mid R)
+\sigma_s(\{Y,R\}\mid R)
\leq
\frac{38}{21}\frac{\beta}{\alpha}.
\label{eq:GR_ineq_1}
\end{equation}

Since $\frac{q(\{G,R\})}{q(\{G,Y,R\})}=1$, applying \eqref{eq:w-inducement} to
$\{G,R\}\mathbin{\&}\{G,Y,R\}$ gives
\begin{equation*}
19
\geq
19\bigl[
\sigma_s(\{G,R\}\mid G)
+\sigma_s(\{G,Y,R\}\mid G)
\bigr]
\geq
21\bigl[
\sigma_s(\{G,R\}\mid R)
+\sigma_s(\{G,Y,R\}\mid R)
\bigr].
\end{equation*}
Since type $R$'s other feasible messages are $\{R\}$ and $\{Y,R\}$, this implies
\begin{equation}
\sigma_s(\{R\}\mid R)
+\sigma_s(\{Y,R\}\mid R)
\geq
\frac{2}{21}.
\label{eq:GR_ineq_2}
\end{equation}
Under Condition \ref{con:beta-alpha}, the upper bound in \eqref{eq:GR_ineq_1} is below $2/21$, contradicting \eqref{eq:GR_ineq_2}. Thus, type $G$ cannot use $\{G,R\}$.

Therefore, under Condition \ref{con:beta-alpha}, type $G$ sends only $\{G\}$ in any PBE.

We next show that types $Y$ and $R$ cannot use a common message. Since $q(\{Y\})=0$, type $Y$ guarantees a payoff of $200$ by sending $\{Y\}$. Consider any message $m$ used by type $Y$. For every $m'\in M_q$, the observation $m\mathbin{\&}m'$ rules out state $G$, because type $G$ sends only $\{G\}$ and $q(\{G\})=0$. The receiver therefore strictly prefers $x$ to $w$. Since $\{Y\}$ guarantees type $Y$ a payoff of $200$, $m$ must induce $x$ for every $m'\in M_q$.

If type $R$ also used $m$, it would obtain zero. However, deviating to $\{R\}$ gives type $R$ a strictly positive payoff because $q(\{R\})>0$ and $\{R\}\mathbin{\&}\{R\}$ identifies state $R$ and induces $y$. Thus, types $Y$ and $R$ cannot use a common message. Together with type $G$ sending only $\{G\}$, this establishes that every PBE is a sender-separating equilibrium for the class of RGPs satisfying the specified parameter restrictions and Condition \ref{con:beta-alpha}. Since $\Gamma^{\mathrm{SIM}}(q)$ is a finite extensive-form game with perfect recall, a perfect Bayesian equilibrium exists for every $q$ in this class.

\end{proof}

\clearpage
\setcounter{figure}{0}
\setcounter{table}{0}
\renewcommand{\thefigure}{\thesection\arabic{figure}}
\renewcommand{\thetable}{\thesection\arabic{table}}
\renewcommand{\theHfigure}{\theHsection.\arabic{figure}}
\renewcommand{\theHtable}{\theHsection.\arabic{table}}
\newcommand{\instructionref}{The accompanying \emph{Experimental Instructions} reproduce the questions and the payment rule.}
\newcommand{\payoffref}{Figure~\ref{fig:section4-sender-belief-payoff}}
\newcommand{\inferenceref}{Table~\ref{tab:receiver-inference-by-state}}

\section{Supplementary Results}
\subsection{Sender Disclosure and Beliefs}

\begin{table}[H]
  \centering\small
  \caption{\textbf{Treatment effects on sender strategy categories.}}
  \label{tab:figure1-regressions}
  \begin{tblr}{
width=\linewidth, colspec={Q[l,wd=3.0cm] *{6}{X[c]}}, rowsep=2pt, colsep=3pt
}
\toprule
 & \SetCell[c=3]{c} All rounds & & & \SetCell[c=3]{c} Final round & & \\
\cmidrule[lr]{2-4}\cmidrule[lr]{5-7}
 & (1) & (2) & (3) & (4) & (5) & (6) \\
 & FR & PD & Other & FR & PD & Other \\
\midrule
SIM & 0.141** & -0.168*** & 0.027** & 0.114 & -0.159 & 0.045 \\
 & (0.063) & (0.059) & (0.012) & (0.110) & (0.103) & (0.032) \\
\midrule
Round fixed effects & Yes & Yes & Yes & No & No & No \\
Matched-sequence fixed effects & Yes & Yes & Yes & Yes & Yes & Yes \\
\midrule
BL mean & 0.589 & 0.411 & 0.000 & 0.622 & 0.378 & 0.000 \\
Observations & 890 & 890 & 890 & 89 & 89 & 89 \\
Senders & 89 & 89 & 89 & 89 & 89 & 89 \\
R-squared & 0.327 & 0.351 & 0.244 & 0.426 & 0.471 & 0.512 \\
\bottomrule
\end{tblr}\par\smallskip
\begin{minipage}{\linewidth}
\setstretch{1.0}\footnotesize
\noindent \textit{Notes:} Each column reports a linear probability model for the indicated sender-strategy category. SIM is the treatment indicator; BL is the omitted treatment. All-round specifications use paid sender-rounds and include round and matched-sequence fixed effects. Final-round specifications include matched-sequence fixed effects.\par
\noindent FR requires distinct submitted messages across states G, Y, and R. PD requires identical submitted messages in G and Y and a different message in R. Other contains all remaining strategies. BL mean is the unadjusted dependent-variable mean.\par
\noindent Standard errors clustered by sender are in parentheses. \(^{***}p<0.010\), \(^{**}p<0.050\), \(^{*}p<0.100\).
\end{minipage}

\end{table}

\clearpage
\begin{figure}[H]\centering
  \includegraphics[width=\textwidth]{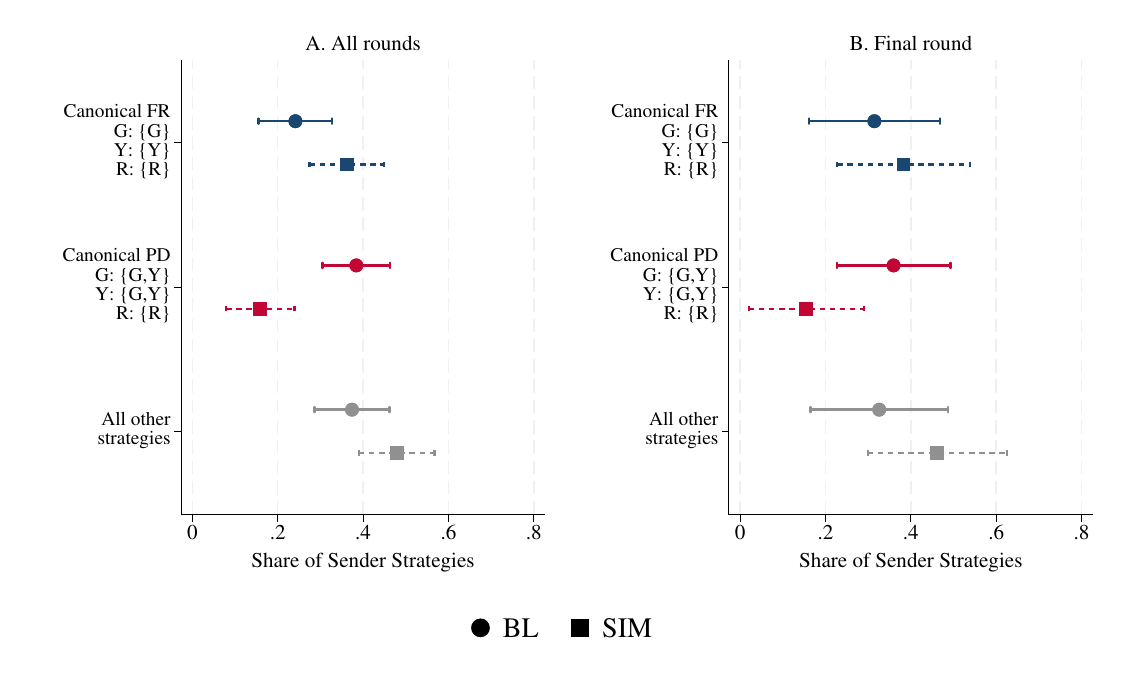}
  \caption{\textbf{Canonical sender strategies by treatment.} Canonical FR uses $\{G\}$ in $G$, $\{Y\}$ in $Y$, and $\{R\}$ in $R$. Canonical PD uses $\{G,Y\}$ in $G$ and $Y$, and $\{R\}$ in $R$. Other includes all remaining strategies. Circles (BL) and squares (SIM) are adjusted means from linear probability models with matched-sequence fixed effects. Whiskers show 95\% confidence intervals clustered by sender. Panel A uses all rounds (450 BL and 440 SIM sender-rounds) and adds round fixed effects. Panel B uses the final round (45 BL and 44 SIM senders).}
  \label{fig:canonical-strategies}
\end{figure}

\clearpage
\begin{figure}[H]\centering
  \includegraphics[width=\textwidth]{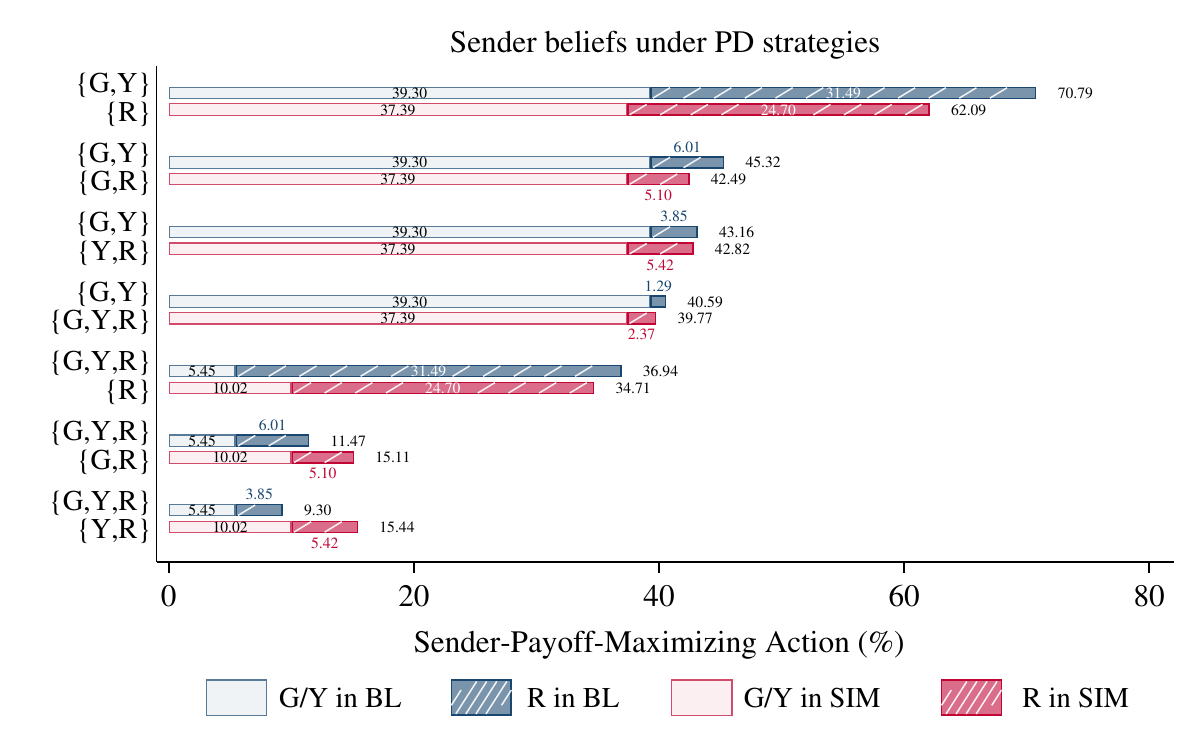}
  \caption{\textbf{Belief-based probabilities of attaining maximum sender payoffs under PD strategies.} A PD strategy uses the same message in states $G$ and $Y$ and a different message in state $R$. Each two-line strategy label gives the message used in $G$ and $Y$ first and the message used in $R$ second. Because the states are equally likely, the total displayed for a strategy is $\frac{2}{3}\Pr_i(w\mid m_{GY})+\frac{1}{3}\Pr_i(y\mid m_R)$, where $w$ is the sender-payoff-maximizing receiver action in states $G$ and $Y$, and $y$ is sender-payoff-maximizing in state $R$. The light unpatterned segment corresponds to states $G$ and $Y$, while the dark, diagonally patterned segment corresponds to state $R$. Segment labels report the two weighted state components in percentage points; the label at the right endpoint reports their total. Within each strategy pair, the upper blue bar is BL and the lower red bar is SIM. Bars are raw treatment means. Beliefs were elicited once, in the final round; the sample contains $45$ BL and $44$ SIM senders.}
  \label{fig:sender-beliefs-all-pd-strategies}
\end{figure}

\clearpage
\subsection{Matched-Session Comparisons}
Participants were randomly assigned to sessions. Table~\ref{tab:sender-session-pairs} reports the SIM--BL difference within each of the five session pairs matched on state-draw sequences. PD use was lower and FR use higher in SIM in four of the five pairs. The mean payoff from senders' best PD strategies, imputed from their beliefs, was lower in SIM in all five.

\begin{table}[H]\centering
\caption{Within-pair differences in sender behavior and belief-imputed payoffs (SIM minus BL)}
\label{tab:sender-session-pairs}
\begingroup\small
\begin{tblr}{width=\linewidth,colspec={X[c] X[1.2,c] X[c] X[c] X[1.25,c]},colsep=3pt,rowsep=2pt}
\toprule
Matched pair & {\(\{G\}\) in Green\\(pp)} & {PD use\\(pp)} & {FR use\\(pp)} & {Best PD payoff\\(points)} \\
\midrule
1 & \(-11.11\) & \(-14.44\) & \(+14.44\) & \(-39.63\) \\
2 & \(+66.67\) & \(-46.67\) & \(+46.67\) & \(-14.00\) \\
3 & \(-22.22\) & \(+12.22\) & \(-21.11\) & \(-1.67\) \\
4 & \(+5.56\) & \(-16.39\) & \(+16.39\) & \(-8.97\) \\
5 & \(+11.11\) & \(-14.44\) & \(+10.00\) & \(-9.56\) \\
\bottomrule
\end{tblr}
\endgroup\par\smallskip
\begin{minipage}{\linewidth}\setstretch{1.0}\footnotesize
\noindent \textit{Notes:} Entries are unadjusted differences in session means (SIM minus BL). The first outcome uses all final-round senders, regardless of the realized state. PD and FR use all ten rounds. Share differences are in percentage points (pp). We maximize expected payoff over the seven PD strategies using each sender's final-round beliefs, then average across senders. All senders are included: nine per session except eight in the SIM session of pair 4.
\end{minipage}
\end{table}

\clearpage
\subsection{Receiver Inference}
\begin{table}[H]\centering
\caption{Receiver inference by state: all-round sender strategies}
\label{tab:receiver-inference-all-rounds}
\begingroup\small
\begin{tblr}{
    width=\linewidth,
    colspec={X[1.20,l] *{2}{X[0.78,c]} X[0.92,c] X[1.23,c] X[1.42,c]},
    rowsep=2pt,
    colsep=3pt
}
\toprule
& {BL\\mean} & {SIM\\mean} & {SIM--BL}
& {Receiver-only\\\(p\)-value}
& {Joint-bootstrap\\\(p\)-value} \\
\midrule

\textbf{Brier score}
& 0.239 & 0.315 & 0.075 & $<0.001$ & 0.063 \\
\quad $BS(G)$
& 0.406 & 0.299 & -0.106 & 0.028 & 0.215 \\
\quad $BS(Y)$
& 0.290 & 0.292 & 0.002 & 0.971 & 0.973 \\
\quad $BS(R)$
& 0.022 & 0.352 & 0.330 & $<0.001$ & $<0.001$ \\

\midrule

\textbf{Entropy}
& 0.230 & 0.368 & 0.138 & $<0.001$ & 0.002 \\
\quad $H(G)$
& 0.254 & 0.240 & -0.014 & 0.696 & 0.821 \\
\quad $H(Y)$
& 0.397 & 0.403 & 0.007 & 0.872 & 0.910 \\
\quad $H(R)$
& 0.038 & 0.460 & 0.422 & $<0.001$ & $<0.001$ \\

\midrule
Senders & 45 & 44 & & & \\
Receivers & 45 & 44 & & & \\
\bottomrule
\end{tblr}
\endgroup\par\smallskip
\begin{minipage}{\linewidth}
\setstretch{1.0}\footnotesize
\noindent \textit{Notes:} For each state, we weight final-round receiver beliefs by sender-message frequencies from all ten rounds, weighting sender-rounds equally. SIM also integrates over rumors using unordered pairs. Overall scores weight states and receivers equally. Lower Brier scores indicate greater accuracy; lower entropy indicates less uncertainty. Two-sided Welch receiver-only $t$ tests hold sender frequencies fixed. The joint bootstrap resamples matched sender-sequence blocks across treatments within seed and independently resamples receivers within treatment and session. The unmatched BL sequence remains BL-only. Scores are recomputed in 19,999 draws (seed 20260910). Bootstrap $p$-values use absolute centered differences and a plus-one correction. No multiplicity adjustment is applied.
\end{minipage}

\end{table}

\clearpage
\section{Experimental Procedures}\label{app:procedures}

\subsection{Participants and Matching}
We recruited participants from the experimental subject pool at Shanghai University of Finance and Economics (SUFE) and randomly assigned them to sessions. We ran ten oTree sessions in June 2026. All five BL sessions and four SIM sessions had 18 participants each. The remaining SIM session had 16. All 178 completed the experiment: 45 senders and 45 receivers in BL, and 44 of each in SIM.

In the ten main rounds, participants kept the same role and were randomly rematched within their session in each round. We paired sessions across treatments by the sequences of state draws assigned to senders. Each of the 44 SIM senders had a BL counterpart with the same sequence of ten states. One BL sender had no counterpart. We retain this sender. Table~\ref{tab:sender-session-pairs} reports descriptive differences within session pairs.

\subsection{Practice and Feedback}
Before the main rounds, everyone practiced both roles against a computer, without a rumor or monetary incentives. Participants first made ten decisions as receivers and then ten as senders. The computer followed the same rules in both treatments. Feedback revealed the state, the sender's messages for each state, the message sent, the receiver's action, and both payoffs.

As receivers, participants faced the following sequence of states and messages. They saw the message before choosing an action and learned the state afterward.

\begin{center}\small
\begin{tblr}{colspec={l *{10}{c}},colsep=3pt,rowsep=2pt}
\toprule
Round & 1 & 2 & 3 & 4 & 5 & 6 & 7 & 8 & 9 & 10 \\
\midrule
State & $G$ & $R$ & $Y$ & $G$ & $R$ & $Y$ & $G$ & $Y$ & $G$ & $R$ \\
Message & $\{G,Y\}$ & $\{R\}$ & $\{G,Y,R\}$ & $\{G,Y\}$ & $\{G,Y,R\}$ & $\{G,Y\}$ & $\{G,Y\}$ & $\{G,Y,R\}$ & $\{G,Y\}$ & $\{R\}$ \\
\bottomrule
\end{tblr}
\end{center}

As senders, participants faced the states $Y,Y,R,Y,G,R,Y,G,G,Y$. Unlike a human receiver, the computer could condition on the state and the sender's entire strategy. It chose $w$, $x$, or $y$ for the singleton messages $\{G\}$, $\{Y\}$, or $\{R\}$, respectively, and $z$ for $\{G,R\}$ or $\{Y,R\}$. For $\{G,Y\}$ and $\{G,Y,R\}$ its response depended on the strategy:
\begin{itemize}\setlength{\itemsep}{1pt}
  \item If the messages for $G$ and $Y$ differed, it chose $w$ in $G$, $x$ in $Y$, and $z$ in $R$.
  \item Under PD, it chose $w$ in $G$ and $Y$, and $y$ in $R$.
  \item If all three messages coincided, it chose $z$.
\end{itemize}

\subsection{Earnings}
One randomly selected main round determined game earnings. Participants could earn another 150 points in the belief task. At 12 points per yuan, recorded earnings from the two tasks averaged RMB~25.03 per participant across BL and SIM.

\clearpage
\section{Belief Elicitation and Measurement}\label{app:measurement}
We elicited beliefs without prior announcement in round 10, before participants saw the outcome of that round. The task asked participants to report probabilities in percentages. For the calculations below, we divide each report by 100. \instructionref

\subsection{Sender Beliefs and Imputed Payoffs}
For each of the seven possible messages, senders reported the probability that a receiver would choose each of the four actions. Thus, each sender reported seven distributions, or 28 probabilities, in either treatment. In SIM the question explicitly included the random second message. We therefore use each report directly, without averaging it over the rumor distribution a second time.

Write $p_i(a\mid m)$ for sender $i$'s reported probability of action $a$ after sending $m$. For a PD strategy, let $m$ denote the common message in $G$ and $Y$ and $r$ the distinct message in $R$. The sender's expected payoff in points is
\[
 V_i(m,r)=\frac{500p_i(w\mid m)+350p_i(x\mid m)+200p_i(y\mid r)}{3}.
\]
The coefficients add the sender's payoffs across the states in which each message is sent: $200+300$ for $w$, $150+200$ for $x$, and $200$ for $y$ in $R$. The three states have equal prior probabilities.

\paragraph{Example.} Suppose a sender assigns probabilities $0.60$ to $w$ and $0.20$ to $x$ after $\{G,Y\}$ and $0.90$ to $y$ after $\{R\}$. The canonical PD strategy then yields
\[
 (500\times0.60+350\times0.20+200\times0.90)/3\simeq183.33
\]
points. The example illustrates one strategy for one sender.

\paragraph{From strategies to senders.} Four messages are feasible in each state, giving $4^3=64$ strategies. Of these, 42 use three distinct messages (FR), seven are PD, and 15 are Other. For PD, pooling on $\{G,Y\}$ allows four messages in $R$; pooling on $\{G,Y,R\}$ allows three because the message in $R$ must differ. For each sender we maximize expected payoff within each category before taking treatment means (\payoffref, Panel~A). If several PD strategies tie for the maximum, we average the corresponding action probabilities within that sender before averaging across senders (\payoffref, Panel~B). Figure~\ref{fig:sender-beliefs-all-pd-strategies} instead evaluates each PD strategy separately.

\clearpage
\subsection{Receiver Beliefs and Observation Weights}
Receivers reported a probability for each state after each possible observation. In BL there are seven messages, hence 21 probability entries. In SIM, seven sender messages and five possible rumors give 35 source assignments. When both distinct messages are in the rumor support, reversing their sources gives the same observation. Removing these $\binom{5}{2}=10$ duplicates leaves 25 unordered pairs, including five pairs of identical messages, and 75 probability entries. The treatment comparison does not separately identify the effect of this difference in elicitation burden.

Let $f(m\mid s)$ be the fraction of senders in a treatment who specify $m$ in state $s$. We use every state contingency, regardless of the state drawn. \inferenceref{} uses round 10. Table~\ref{tab:receiver-inference-all-rounds} pools sender-rounds equally across all ten rounds. Both use only the beliefs elicited in round 10.

In BL the observation weight conditional on $s$ is $f(m\mid s)$. In SIM, for distinct messages $m$ and $n$, it is
\[
 f(m\mid s)q^{\ast}(n)+f(n\mid s)q^{\ast}(m).
\]
For identical messages it is $f(m\mid s)q^{\ast}(m)$, counted once. For example, the pair consisting of $\{G,Y\}$ and $\{G,R\}$ can arise in $G$ from either assignment. In $Y$, only $\{G,Y\}$ can be the sender's message.

\subsection{Accuracy, Uncertainty, and Inference}
For each receiver and state, we first score the reported distribution at each observation and then average the scores using the weights above. For example, with probabilities $0.70$, $0.20$, and $0.10$ on $G$, $Y$, and $R$, the Brier score in $G$ and entropy are
\[
\begin{aligned}
 B_G&=(0.70-1)^2+0.20^2+0.10^2=0.140,\\
 H&=-0.70\ln 0.70-0.20\ln 0.20-0.10\ln 0.10\simeq0.802.
\end{aligned}
\]
The Brier score uses the true state; entropy depends only on the reported distribution. We use $0\ln 0=0$. Overall scores give each state weight $1/3$ and each receiver equal weight within treatment.

\paragraph{Receiver-only and joint tests.} The two-sided Welch test holds sender frequencies fixed and compares receiver means. The joint bootstrap also allows those frequencies to vary. Within each session pair, we resample sender histories with replacement, drawing matched sequences together. The unmatched BL sequence contributes only to BL when drawn. We independently resample receivers within each session. Each draw recomputes the weights and the SIM minus BL difference $D_b^*$, holding the rumor rule fixed. For observed difference $D$ and 19,999 draws (seed 20260910), the two-sided $p$-value is
\[
 p=\frac{1+\#\{b:|D_b^*-D|\geq |D|\}}{20{,}000}.
\]

\end{document}